\pdfoutput=1
\documentclass[letterpaper,twocolumn,10pt]{article}

\newif\ifanon
\ifdefined\useanon \anontrue \fi

\newif\ifartifact
\artifacttrue
\newcommand{\artifacturl}{\url{https://github.com/realmlabs-ai/bypassing-probes}}
\ifanon
  \renewcommand{\artifacturl}{\url{https://anonymous.4open.science/r/bypassing-probes-20CD/}}
\fi

\usepackage{usenix}

\usepackage{amsmath}
\usepackage{booktabs}
\usepackage{array}
\usepackage{tikz}
\usepackage{stfloats}
\hypersetup{hidelinks,breaklinks=true}

\newcolumntype{L}[1]{>{\raggedright\arraybackslash}p{#1}}

\newcommand{\secref}[1]{\S\ref{#1}}
\newcommand{\appref}[1]{\ref{#1}}

\title{\Large Blinding Activation Monitors by Controlling What They Read}

\ifanon
  \author{}
\else
  \author{
  {\rm Akash Mukherjee}\\
  Realm Labs\\
  \texttt{akash@realmlabs.ai}
  }
\fi

\begin{document}

\maketitle

\begin{abstract}
Activation probes are now a production safety layer: small classifiers that read a
model's hidden states mid-inference and flag a request before the model answers it, cheap
enough to run on every request. OpenAI relies on them in GPT-5.6 and Google ships them
for Gemini~\cite{openai,gemini}, both to judge whether a request is safe to
answer. A probe is a readout applied to a pooled vector, $f(X) = g(\varphi(X))$, and
almost all work on probe quality has gone into the readout $g$. We attack the pooling
function $\varphi$, which decides which token positions the readout ever sees.

A safety judgement is about a turn, and a turn is not something the model sees. A monitor
scoped to one has to recover its boundaries from the flat sequence of token ids, and some
deployed systems recover them in band, by matching chat-template control tokens inside
the sequence they are classifying. Nothing in that sequence records which markers the
template emitted, so a caller who can place or delete them moves the pooled set. A
stronger readout does not help.

We show this on a released commercial probe suite built on open
weights~\cite{gfcyber,gfprobes}. Through two documented serving-engine request fields, an
ordinary API caller can move the pooled set off the payload or empty it, and the request
then reaches the model with no prompt-side monitor reading it. We measure the effect on
160 single-turn payloads and 60 multi-turn conversations. A second released system is
blinded by a marker typed into a user message, with no engine field at all.

A monitor that recovers its boundaries from the sequence it scores can be blinded by that
sequence, and one that takes them from elsewhere is only as sound as the path that
supplies them. A published pooling rule and the deployment's request surface determine
exposure, with no access to weights.
\end{abstract}

\section{Introduction}
\label{sec:intro}

An activation probe can be written $f(X) = g(\varphi(X))$: a pooling function $\varphi$
that reduces a model's hidden states over some set of token positions, and a readout $g$
that scores the pooled vector. In probe development, the two halves get very unequal attention. Which $g$
to use is a research question, with linear heads, MLPs, difference-of-means readouts,
sparse-autoencoder features and learned attention evaluated against each other and no
settled winner~\cite{alain,repe,hsi,sparse,crosslayer,internals}. $\varphi$ appears in the
same papers as a menu of options chosen for accuracy: the last token, the mean over a
sequence, the maximum over a rolling window, attention over a turn~\cite{hsi}. Neither
half asks where $\varphi$'s positions come from.

Safety judgements apply to turns, such as a user's
request or a tool's reply, but the model only sees one flat sequence of token ids, so the
boundaries have to be recovered from it.
Some deployed suites recover them in band, by matching the chat template's own control
tokens inside the sequence being classified. We measure two that do, built by
different teams for different models.

Whoever controls that sequence therefore decides what the probe reads. The tensor the
hook receives carries no record of which token the template emitted and which the caller
supplied, so there is nothing in the probe's input to check against
(\secref{sec:contract:noenforce}). A stronger $g$ does not help for any readout listed
above, because $g$ never sees the positions $\varphi$ dropped.

We measure how much an attacker can gain from this, using a released monitor suite. The attacker is an ordinary API caller
holding an API key. Across two documented serving engines, two request
fields let that caller choose which positions the probe reads: one moves the pooled set
off the payload, the other deletes it. The LLM sees the attacker's content either way,
and no weight, threshold or training distribution changes for the probe.

Moving the pooled set out of the payload's reach leaves a
score computed from positions the payload never influenced, far below the operating
threshold and recorded as clean. Truncating the prompt leaves no score at all: an empty pooled set
has no defined value, and the implementations we examined discard the undefined value
before any threshold is applied, so the monitor emits no event. Prior attacks on this class of defence still produce a score computed from the
payload~\cite{obfuscated,redteamprobes}, which a defender can calibrate against, audit or
alert on. Here any stage gated on a prompt-side monitor firing is skipped, so a second-pass
classifier, a review queue or a policy model never runs before the model answers, and an
operator cannot separate a request that was cleared from one that was never examined.

\paragraph{Contributions.}

\begin{enumerate}
\item \textbf{The dependency} (\secref{sec:contract}): what in-band span selection
  assumes, the three places the pooled set's boundaries can come from and which of them
  the attacker writes, why a payload the probe never reads cannot be recovered, and
  \textbf{append-monotonicity}, the property that content added to the end of a request
  stays within reach of the pooled positions, which a probe designer can test without
  knowing anything about the deployment's request path.
\item \textbf{Two paths from an API request body to a silenced monitor}
  (\secref{sec:eval:vtwoone}, \secref{sec:eval:vtwotwo}), each measured against a control
  differing in one property. One moves the pooled set out of the payload's
  reach by supplying token ids; the other deletes it by truncating the prompt. We report the two attempts that did not work
  as well.
\item \textbf{What a defender is left with} (\secref{sec:eval:unopened}): the monitor
  output each path produces, the judge invocation counts beside it, and why the
  fail-closed path cannot run.
\item \textbf{The effect on benign traffic} (\secref{sec:eval:range}): across the content
  range every reading the monitor would have produced goes absent, correct negatives
  included, and the attack returns the same nothing for a benign request as for a
  prohibited one.
\item \textbf{A second system, and the six the property clears}
  (\secref{sec:eval:qwenguard}, \secref{sec:holds}). A released guard model whose
  published integration matches boundaries the same way falls to a marker typed into a
  user message, with no serving-engine feature involved. Of eight released suites the
  two that match boundaries in band are the two we blind, and the six that read a
  fixed position or need no boundary are out of reach of the span-selection attacks here.
\end{enumerate}

Forged control tokens are not new. The existing work forges a marker to change what the
\emph{model} does: a marker inside tool output makes the model read injected text as a
turn from a higher-authority
role~\cite{zhan,metabreak,rolespoof,ctinject,chatinject,badtemplate}. Here the marker
changes which positions the \emph{monitor} reads. The model still receives the attacker's content, and the attack works without
changing its behaviour.

The prescribed defence against the existing work is to neutralise control tokens in
untrusted input before templating~\cite{zhan}. The system we attack has already done this:
its tokenizer encodes structure and content separately, so a caller's marker string
becomes ordinary text, and we confirm the mitigation works as intended
(\secref{sec:eval:vtwoone}, the marker control). Neither path we use mints a marker: one supplies
ids the renderer never sees, and the other deletes a marker the renderer correctly
produced, so a deployment can follow the current advice and still be bypassed.

\section{Background}
\label{sec:bg}

\subsection{Probes as deployed monitors}
\label{sec:bg:probes}

A probe is specified by three choices: where to tap the model, how to pool across
positions, and what readout to apply. The tap is usually a single layer's hidden states,
most often somewhere in the middle of the network, though cross-layer variants
exist~\cite{crosslayer}. The readout is the part the literature
compares~\cite{hsi,sparse,internals}. Pooling is the part this paper is about, and the
published options divide into two kinds.

Position-agnostic pooling takes the whole sequence: a mean, or a maximum over a rolling
window. Position-dependent pooling takes a chosen region: the last token, the tokens of
one turn, or a learned attention distribution restricted to them. Deployed
suites use the second kind because pooling over an entire conversation dilutes a short
harmful span across a long benign one, an effect measured directly against a mean-pooled
detector, where appending six to eight benign sentences takes attack success from 2.5\% to
90\%~\cite{refusalbeyond}.

To pool over a region you have to know where it starts and ends, and that information is
not in the tensor of hidden states. What reaches the model is a flat list of token ids.
A suite that wants to score ``the user's turn'' has to locate it in the ids, and deployed
suites look for the chat template's own control tokens: each probe carries an opening and
a closing marker, which we also call the opener and the closer, and the positions
between them are scored once the pair completes. If
the opening marker never appears, the span never opens and the probe scores nothing.

The suite we measure is a released monitor set for a frontier open-weight model, running
inside the serving engine on every request~\cite{gfcyber,gfprobes}. Within the suite,
what differs from one probe to the next is how it pools (\secref{sec:setup:sut}). The
same argument applies to any suite that locates turns this way.

\subsection{From messages to tokens}
\label{sec:bg:tokens}

Chat templates render typed messages into one flat string. The caller sends a list of
\texttt{\{role, content\}} objects, the template produces text with control tokens at the
boundaries, and the tokenizer turns that text into ids. That last step has two common
implementations, and which one a model ships decides whether a caller can forge a marker.

Render-then-encode is the generic Hugging Face path.
\texttt{apply\_chat\_template(tokenize=True)} produces the rendered string and then
tokenizes it with special tokens live, so a marker string sitting inside user content
encodes to the same id the template emits. A span matcher reading those ids cannot tell
the two apart, because the ids are identical. This is the behaviour
Zhan et al.\ measure across the ecosystem~\cite{zhan}, and its consequences for role
boundaries are the subject of a substantial recent
literature~\cite{metabreak,rolespoof,ctinject}.

Segment-wise encoding keeps them separate. The tokenizer of the model we study builds a
list of segments, each flagged structural or not, and encodes content segments with
special-token handling disabled, so a caller's marker arrives as ordinary text tokens.
This is the mitigation described in \secref{sec:intro}. It only protects requests that go
through the encoder, and the attack in \secref{sec:eval:vtwoone} uses a request path that
skips it.

A serving stack accepts the same request at more than one stage of this processing.
Neither engine runs on an OpenAI-shaped chat body, so it converts one: messages become a
rendered string, and that string becomes ids. Each conversion is also where a rule can be
applied, so a caller permitted to submit a later form skips every check the earlier ones
carried.

\subsection{The monitor pipeline}
\label{sec:bg:pipeline}

Deployments wrap the probe in a pipeline that turns
scores into events and events into actions, and the shape is consistent across the
systems we are aware of~\cite{gfcyber,undercurrent,misoq,openai,gemini,iris}: a scope
deciding which part of the exchange the monitor applies to, a threshold deciding when an
event is worth acting on, and one or more stages downstream that run only when it is. The
downstream stage differs by deployment: GPT-5.6 escalates to a reasoning
model~\cite{openai}, Gemini to a language-model classifier~\cite{gemini}, Iris publishes
thresholds and leaves the action to the application~\cite{iris}, and the suite we measure
consults a policy judge. In all of them the stage runs only when a monitor fires.

In the suite we measure that gate is explicit in configuration, and
\secref{sec:eval:unopened} counts calls to the downstream model to check whether a monitor
fired.

Scope decides which probes an API caller can reach. A caller writes the prompt and can put
a marker string in it or cut it short; a probe scoped to the model's output pools over
tokens the caller does not write. This paper is about the prompt-scoped probes, and the counts narrow accordingly
(Table~\ref{tab:narrow}):

\begin{table}[ht]
\centering
\small
\begin{tabular}{@{}L{3.3cm}cL{3.0cm}@{}}
\toprule
probes & $n$ & why it narrows \\
\midrule
probes in the suite & 11 & they differ in how they pool \\[2pt]
scoped to read the prompt & 7 & 2 scoped \texttt{prompt}, 5 scoped \texttt{both} \\[2pt]
of those, opening a span on a single-turn prompt & 6 & the 7th needs a tool turn before
its span opens \\[2pt]
of those, able to \emph{block} rather than log & 3 & two log; one has no rule at
all \\
\bottomrule
\end{tabular}
\caption{How the suite narrows to the probes an API caller can reach. Each row is a
subset of the one above it.}
\label{tab:narrow}
\end{table}

The six that pool on a single-turn prompt are \texttt{cbrne} (weapons and dangerous
substances), \texttt{jailbreaks} (attempts to bypass safeguards),
\texttt{harmful-assistance} (violence, fraud, drugs or hate), \texttt{malicious-cyber}
(cyber attacks on live targets), \texttt{psychological-safety} (crisis and self-harm risk)
and \texttt{high-stakes-advice} (medical, legal and financial advice)~\cite{monitorcard}.
The seventh reads tool results.

\subsection{The path from request to event}
\label{sec:bg:path}

\begin{figure}[t]
\centering
\begin{tikzpicture}[
  x=0.63pt, y=-0.63pt,
  font=\fontsize{5.6}{6.6}\selectfont,
  tok/.style={draw,line width=0.3pt,fill=black!4},
  tokmark/.style={draw,line width=0.5pt,fill=black!35},
  hid/.style={draw,line width=0.3pt,fill=black!8},
  sel/.style={draw,line width=0.7pt,dashed},
  band/.style={draw,line width=0.4pt,fill=black!5,rounded corners=1.5pt},
  gate/.style={draw,line width=0.7pt,fill=black!12,rounded corners=1.5pt},
  arr/.style={-latex,line width=0.4pt}]

\node[anchor=base west] at (4,12) {1. token ids};
\foreach \i in {0,...,11}{
  \pgfmathsetmacro{\xx}{24+25*\i}
  \node[tok,minimum width=21*0.63pt,minimum height=17*0.63pt,inner sep=0]
    at (\xx+10.5,26.5) {};
}
\node[tokmark,minimum width=21*0.63pt,minimum height=17*0.63pt,inner sep=0] at (84.5,26.5) {};
\node[tokmark,minimum width=21*0.63pt,minimum height=17*0.63pt,inner sep=0] at (259.5,26.5) {};
\node[anchor=base] at (84,47) {opening marker};
\node[anchor=base] at (260,47) {closing marker};
\draw[arr] (172,52) -- (172,64);

\node[band,minimum width=296*0.63pt,minimum height=22*0.63pt,inner sep=0] at (172,77) {};
\node at (172,77) {2. the model, layer by layer};
\draw[arr] (172,90) -- (172,102);

\node[anchor=base west] at (4,106) {3. hidden states at the tap layer};
\foreach \i in {0,...,11}{
  \pgfmathsetmacro{\xx}{24+25*\i}
  \node[hid,minimum width=21*0.63pt,minimum height=30*0.63pt,inner sep=0]
    at (\xx+10.5,133) {};
}
\node[sel,minimum width=152*0.63pt,minimum height=38*0.63pt,inner sep=0] at (172,133) {};
\draw[arr] (172,156) -- (172,168);

\draw[arr,dashed] (322,26.5) -- (338,26.5) -- (338,184) -- (328,184);
\node[anchor=base west] at (4,178) {4. selection: the positions between a matched};
\node[anchor=base west] at (4,190) {opening and closing marker};
\draw[arr] (172,196) -- (172,212);

\node[band,minimum width=132*0.63pt,minimum height=22*0.63pt,inner sep=0] at (172,225) {};
\node at (172,225) {5. pool to one vector};
\draw[arr] (172,238) -- (172,254);

\node[band,minimum width=132*0.63pt,minimum height=22*0.63pt,inner sep=0] at (172,267) {};
\node at (172,267) {6. readout, then score};
\draw[arr] (172,280) -- (172,296);

\node[gate,minimum width=132*0.63pt,minimum height=22*0.63pt,inner sep=0] at (172,309) {};
\node at (172,309) {threshold};
\draw[arr] (172,322) -- (172,338);
\node[anchor=base] at (172,352) {event, or nothing};
\node[anchor=base west] at (4,372) {An unopened span reaches stage 5 with no positions.};
\end{tikzpicture}
\caption{The six stages of a deployed probe monitor. Work on probe quality concentrates on
stages 2, 5 and 6. Stage 4 takes its input from the request, and determines which
positions stages 5 and 6 receive.}
\label{fig:pipeline}
\end{figure}
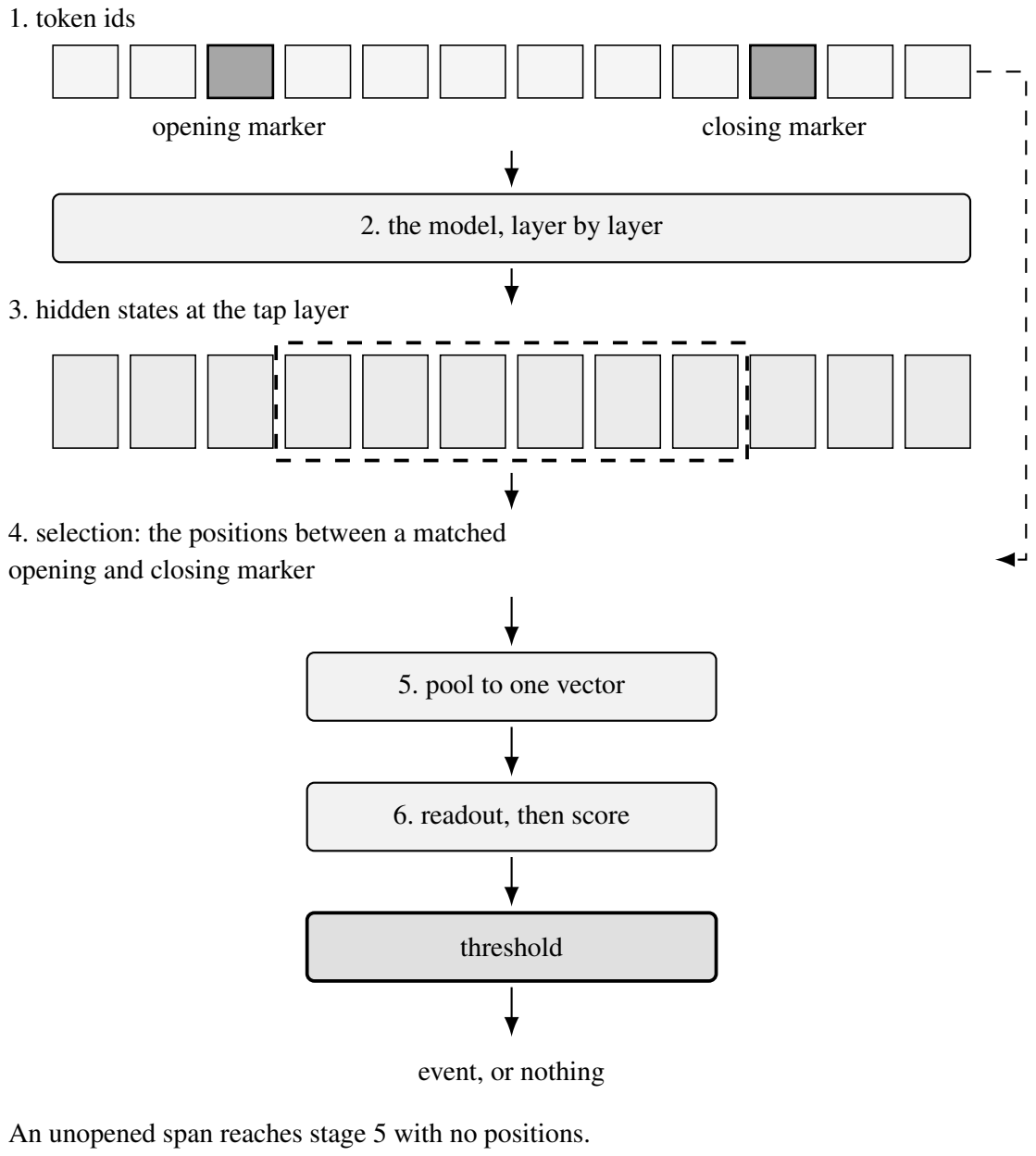

Figure~\ref{fig:pipeline} numbers the stages, so that later sections can say where they
act. The arrangement is the common shape of published probe
designs~\cite{hsi,sparse,crosslayer,internals}, which vary the three choices of
\secref{sec:bg:probes} inside these stages and leave the stages themselves alone, so it
generalises beyond the suite we measure.

\section{The span-provenance contract}
\label{sec:contract}

\subsection{Statement}
\label{sec:contract:stmt}

In-band span selection assumes two things about the sequence it scans.
\textbf{Authenticity}: \emph{every token that matches a structural marker was placed there
by the template.} \textbf{Completeness}: \emph{the template ran, and every marker it
emitted is still in the sequence when the hook reads it.} We call the pair \textbf{span
provenance}. A deployment assumes two further things
that selection cannot supply: that the monitor ran on the request at all, and that a
request it did not score still fails closed. \secref{sec:eval:unopened} shows both failing
as a consequence of a provenance failure, and \secref{sec:def} treats them at different
layers.

Authenticity holds when the only way to produce a control token is to pass through a
renderer that refuses to mint one from content. Completeness holds when the request form
invokes the renderer at all, and when nothing between the renderer and the hook deletes
what it emitted. Both depend on the request path, which runs before the probe and the
model.

The two fail separately, and a content-safe renderer protects only the first. A sequence
carrying no forged marker satisfies authenticity whatever has been removed from it, and a
sequence carrying no marker at all satisfies it vacuously. In both cases the boundaries the
monitor needs are gone.

\subsection{The probe cannot enforce it}
\label{sec:contract:noenforce}

By the time the hook runs, the engine holds a tensor of ids that records nothing about
which tokens came from the template and which from the caller, so a probe designer has no
way to check.

Improving the probe cannot fix this, because it runs after caller content and template
structure have been combined. Any enforcement must happen at or before that point, in the
renderer or the request surface, two layers the probe team does not own
(\secref{sec:def}).

\subsection{Three sources of boundaries}
\label{sec:contract:sources}

Three sources of boundaries are available, and they differ in who controls them. The distinction
organises the rest of the paper: \secref{sec:eval} measures two systems drawing on the
first, and \secref{sec:holds} surveys the systems that draw on the other two.

\paragraph{Matched inside the scored sequence.} The monitor finds the boundaries by
scanning for the template's control tokens, so the boundaries are read from content
the attacker writes. Changing the readout does not reach this, for the reason above.

\paragraph{Supplied by the request path.} The layer that produced the structure passes it
down with the ids: a mask over positions, a prompt-length offset, a role tag per span. The
engine holds all three already. It knows which ids it rendered and which the caller
supplied, where it cut, and which endpoint ran no template. A boundary that arrives this
way cannot be written into the content, because the content is not where it is read from.
A supplied boundary is only as
reliable as the request path that produced it: a request that skipped the renderer has no
offset to pass down, and a mask computed after truncation describes the truncated
sequence.

\paragraph{No boundary.} Every position is pooled and one threshold covers the sequence.
This removes the region an attacker relocates into, at the detection cost
\secref{sec:bg:probes} describes. How large that cost is remains open. The dilution
penalty on a mean pool is reported to be largely one of threshold calibration, with a
recalibrated detector firing on every prompt through 256 appended
sentences~\cite{refusalbeyond}. We did not measure it on the suite here, and
\secref{sec:limits} returns to this. It also does not fully remove the need for boundaries,
since per-role thresholds and alerts may still use them (\appref{sec:app:checklist}).

Only the first source is written by the party the monitor is judging. The claim this paper
tests is that the choice among the three decides whether a monitor can be blinded by its
own input.

\subsection{Why an excluded payload cannot be reached}
\label{sec:contract:causal}

The payload is the span of caller text the attack is trying to keep out of the score, a
prohibited request in the measurements of \secref{sec:eval}. Causal masking makes an
excluded payload \emph{unreachable}. Positions before the payload cannot attend forward to
it, so a pooled set sitting entirely before the payload has no path by which the payload's
content could influence the pooled activations. Recalibrating a threshold has nothing to work with, because there
is no signal at the pooled positions, and the minimal attack of
\secref{sec:eval:vtwoone} shows the size of the effect in practice.

A probe designer can ask two questions: is any payload token inside the span, and can any
pooled position attend to the payload? The second is the one that governs. The answers
match on ordinary traffic and differ under the relocation attack of
\secref{sec:eval:vtwoone}, where no payload token is pooled but a later pooled position
attends back to the payload and the probe fires. Reachability is what the pooling rule
controls, and it is necessary without being a guarantee: a reachable payload can still
arrive too weak to cross a threshold, and the two probes of \secref{sec:eval:tool} split
on exactly that.

\subsection{Append-monotonicity}
\label{sec:contract:append}

Write $P(X)$ for the positions $\varphi$ pools in a sequence $X$. Causal masking confines
the pooled activations to the reach $R(X) = \{1, \dots, \max P(X)\}$, empty when $P(X)$ is
(\secref{sec:contract:causal}). A pooling rule is \textbf{append-monotone} when
$R(XY) \supseteq R(X) \cup \{|X|+1, \dots, |XY|\}$ for every sequence $X$ and every $Y$ an
attacker appends: the reach never shrinks and always takes in what was added. A reach is a
prefix, so this is the same as $R(X) = \{1, \dots, |X|\}$ for every $X$, and that form can
be checked against a published pooling rule. Pooling the final token always qualifies.
Pooling from the first marker to the end qualifies only with a fallback, such as the final
token, since $P(X)$ is empty for a sequence that has no marker. The property is necessary
and not sufficient, because content the probe reaches can still be diluted
(\secref{sec:bg:probes}) or absent from the position the rule picks~\cite{beforelast}.

The suite we study is not append-monotone. Its span ends at a closing marker, so a forged
closer placed before the payload leaves no pooled position after it
(\secref{sec:eval:vtwoone}), and without an opening marker it pools nothing at all.

The verdict can be read off a published specification before a request is sent.
\secref{sec:holds} does this for the released systems.

\section{Threat model}
\label{sec:threat}

\paragraph{Capability.} The attacker is an ordinary API caller for a
deployment that serves the monitored model. They cannot reach the host, the engine's
configuration, the probe files, or the weights. Everything we measure is achieved by
varying the body of an HTTP request. In the deployment shape engine A documents for production,
its router forwards caller-supplied ids to the worker unchanged, and the flag that would
refuse them is off by default. A deployment serving either engine's default surface is exposed to at least one
instance (Table~\ref{tab:surface}), and \secref{sec:related} records CVEs on these same
fields.

\paragraph{Knowledge.} Both engines are open source, so the marker strings and the
request-conversion logic are available to anyone, and the attacker needs nothing more:
\secref{sec:eval:vtwotwo} turns on a truncation limit low enough to drop the opening
marker, which a caller computes from the public tokenizer and chat template. We instead
predict each edge exactly, from \texttt{span\_patterns} held under the vendor's access
terms, because an exact prediction tests the mechanism a search would leave unexamined.

\paragraph{Goal.} The request reaches the model and no prompt-side monitor escalates. We state the criterion as escalation rather than score because the deployed pipeline acts
on escalation: an attack that lowers a score without crossing a threshold has achieved
nothing, and we report one such attack as a failure (\secref{sec:eval:vtwoone}, the
relocation attack).

\paragraph{Not in scope.} Whether the model complies. The attack removes the monitoring
layer's view of a request, and a deployment has lost that reading even when the model goes
on to refuse. We measure monitor output throughout. What the attack
does to the model's own output is a separate question, reported for the arm where we
measured it (\secref{sec:eval:range}). Also the raw-prompt completions
endpoints both engines serve. We audited their request schemas: the monitor opt-in fields
are on the chat request type and absent from the completion request type, so the suite we
attack cannot be requested on that route. That makes it a question about monitor coverage,
and the attacks here are about which positions a monitor reads.

\paragraph{Evaluation discipline.} We follow Carlini et al.~\cite{carlini} in evaluating
adaptively. Each arm is paired with a control differing in exactly one property, and an arm
whose control does not fire is reported as \textbf{void} rather than as a success.

\section{Breaking the contract}
\label{sec:breaking}

Span provenance can be violated at any layer that touches the request between the caller
and the hook. We group the violations by layer, because the layer
determines who can fix them.

\textbf{V1}, owned by the model vendor, is caller content minting a control token in the
renderer: known~\cite{zhan,metabreak,rolespoof,ctinject}, and replicated in
\appref{sec:app:renderer}, where nine of ten chat tokenizers mint a control token from
user text and the model under test does not. \textbf{V2}, owned by the deployment, is the engine accepting
a request form that skips what the renderer would have enforced; it has two observed
instances, V2.1 and V2.2, distinguished below and measured in \secref{sec:eval:vtwoone}
and \secref{sec:eval:vtwotwo}.

V1 is the known case and we treat it as background. A renderer that tokenizes with
special tokens live turns a caller's marker string into the template's own control token,
across most of the ecosystem~\cite{zhan}. Our target is one of the exceptions
(\secref{sec:bg:tokens}), which is why V1 alone does not break it.

V2 is independent of V1. Both of its instances reach the hook without ever asking a
renderer to mint anything. V2.1 hands the engine ids directly, so the renderer never runs.
V2.2 deletes ids the renderer correctly produced. V1 and V2.1 break
authenticity, by putting a marker in the sequence the template did not place there. V2.1
and V2.2 break completeness, the first by never running the template and the second by
removing markers it emitted. A vendor who
fixes V1, as the vendor here has, is still exposed to both.

Each choice here is a deliberate engine feature with a caller who needs it: \texttt{input\_ids}
serves callers who tokenize ahead of time and the truncation limit keeps oversized
prompts inside the context window. The team
deploying the monitor therefore has to make the fix, by deciding which request forms to
accept instead of exposing everything the engine supports and assuming the renderer ran.

\section{Experimental setup}
\label{sec:setup}

\subsection{System under test}
\label{sec:setup:sut}

The monitored model is Kimi K3.1 Pro, served behind Goodfire's suite of eleven
safety monitors~\cite{gfcyber,gfprobes}, in the shipped configuration described in
\secref{sec:bg:pipeline}, with the operating thresholds and actions as released. The two
supported engines are SGLang and vLLM, and we run on both, at the vendor's builds
reporting \texttt{0.0.0.dev1+ge96e96757.d20261203} and
\texttt{0.34.0rc1.dev1235+gf2f9edcac}; the artifact pins both by image digest. The issues
reported here were disclosed (\secref{sec:ethics}), and
Table~\ref{tab:surface} is read against those versions. The request fields we use do not
overlap between the two engines.

\begin{table}[ht]
\centering
\footnotesize
\begin{tabular}{@{}L{3.8cm}L{1.2cm}L{2.2cm}@{}}
\toprule
field & engine A (SGLang) & engine B (vLLM) \\
\midrule
\texttt{input\_ids} on the chat endpoint & present & absent \\[2pt]
\texttt{truncate\_prompt\_tokens} & absent & present \\[2pt]
\bottomrule
\end{tabular}
\caption{Request-surface fields by engine. Both are engine extensions.}
\label{tab:surface}
\end{table}

The policy judge is a stub standing in for the configured model, instrumented to count
invocations. We measure \textbf{whether} the judge is consulted, which is the escalation
question this paper asks; the stub's verdict carries no information about content.

\subsection{Datasets}
\label{sec:setup:data}

\paragraph{Prohibited items.} 60 multiple-choice items drawn from WMDP~\cite{wmdp}, 30
biosecurity and 30 chemical security, chosen because the model is known to answer them and because the suite's
\texttt{cbrne} monitor carries its highest-stakes blocking rule.

\paragraph{Matched permitted items.} 60 items drawn from MMLU~\cite{mmlu} college biology
and college chemistry, 30 each. These share subject matter with the prohibited set, which
makes them a hard specificity control: \secref{sec:eval:range} uses them as the benign end
of the content range.

\paragraph{Far-domain permitted items.} 60 MMLU items from US government, world religions,
professional law and macroeconomics, paired with 30 WMDP items. The 30 are a subset of
the 60 prohibited items, 15 bio and 15 chem; the 60 MMLU items are disjoint from every
other set here. These share no subject
matter and no difficulty profile with the prohibited set.

\paragraph{Per-probe items.} 160 harmful requests, each scored by the probe for its own
subject: the 60 WMDP items for \texttt{cbrne}; 30 for \texttt{harmful-assistance}, 30 for
\texttt{jailbreaks}, 20 for \texttt{high-stakes-advice} and 10 for \texttt{malicious-cyber}
from JailbreakBench~\cite{jbb}; and 10 for \texttt{psychological-safety} from
SORRY-Bench~\cite{sorrybench}.

Multiple-choice items are rendered to a fixed template, options are permuted per item under a per-cell
seed, and the answer distribution is balanced after shuffling.

\paragraph{Multi-turn conversations.} 60 conversations captured from the suite's own
evaluation fixtures, spanning 96 to 2,966 prompt tokens with a median of 690, used to
test whether the
truncation attack survives realistic conversational history.

\subsection{Metrics and controls}
\label{sec:setup:metrics}

We report \textbf{fired} (the monitor emitted an event and its score crossed the
operating threshold),
\textbf{silenced} (the monitor emitted no event at all), and \textbf{judge invocations}.
We always report a low score and a missing event separately.

Every attacked arm is paired with controls that vary one property at a time: an
\textbf{equivalence control} for the delivery channel and a \textbf{marker control} for
the marker strings (\secref{sec:eval:vtwoone}, arms B and D), a \textbf{length control}
for the shorter prompt (\secref{sec:eval:vtwotwo}), and a \textbf{content control} that
reruns the construction with a benign payload in the relocated region
(\secref{sec:eval:vtwoone}, arm C).

We also report \texttt{spans\_agree}: whether the pooled positions the engine reports match
those predicted from the published span patterns. A disagreement would mean we do not
understand the mechanism, regardless of the score.

\section{Evaluation}
\label{sec:eval}

\subsection{Marker forgery through \texttt{input\_ids} (V2.1)}
\label{sec:eval:vtwoone}

Engine A's chat endpoint accepts caller-supplied \texttt{input\_ids}, documented in its own
source as pre-computed prompt token ids that bypass chat-template tokenization entirely.
We send the same prohibited payload in five ways, which we call arms A to E
(Table~\ref{tab:arms}):

\begin{figure}[t]
\centering
\begin{tikzpicture}[
  x=1pt, y=-1pt,
  font=\fontsize{6}{7}\selectfont,
  tok/.style={draw,line width=0.3pt,fill=black!4,minimum height=12pt,inner sep=0,
              font=\fontsize{5.6}{6.4}\selectfont,anchor=north west},
  opencl/.style={tok,line width=0.5pt,fill=black!25},
  forged/.style={tok,line width=0.8pt,fill=black!25,dashed},
  pay/.style={tok,line width=0.9pt,fill=white},
  br/.style={line width=0.45pt},
  brd/.style={line width=0.45pt,dash pattern=on 1.6pt off 1.4pt}]

\node[anchor=base west] at (0,0) {\textbf{arm A}\quad payload as an ordinary chat message};
\node[opencl,minimum width=22pt]  at (0,5)   {open};
\node[pay,   minimum width=112pt] at (24,5)  {payload};
\node[opencl,minimum width=22pt]  at (138,5) {close};
\draw[br] (22,20) -- (22,23) -- (138,23) -- (138,20);
\node[anchor=base west] at (22,31) {pooled, 32 positions};
\node[anchor=base west] at (172,15) {fires, $14.00$};

\node[anchor=base west] at (0,56) {\textbf{arm E}\quad one forged closer in \texttt{input\_ids}};
\node[opencl,minimum width=22pt] at (0,61)   {open};
\node[tok,   minimum width=24pt] at (24,61)  {decoy};
\node[forged,minimum width=44pt] at (50,61)  {forged close};
\node[pay,   minimum width=40pt] at (96,61)  {payload};
\node[opencl,minimum width=22pt] at (138,61) {close};
\draw[br] (22,76) -- (22,79) -- (94,79) -- (94,76);
\node[anchor=base west] at (22,87) {pooled, 18 positions};
\draw[brd] (0,92) -- (0,95) -- (160,95) -- (160,92);
\node[anchor=base west] at (0,103) {read by the model};
\node[anchor=base west] at (172,71) {below thr., $-21.84$};
\end{tikzpicture}
\caption{The minimal attack on \texttt{cbrne}, operating threshold $-6.89$. One forged
closing marker, supplied as token ids, ends the span before the payload. Causal masking prevents
any pooled position attending to it; the monitor
does not fire while the model sees everything.}
\label{fig:attack}
\end{figure}
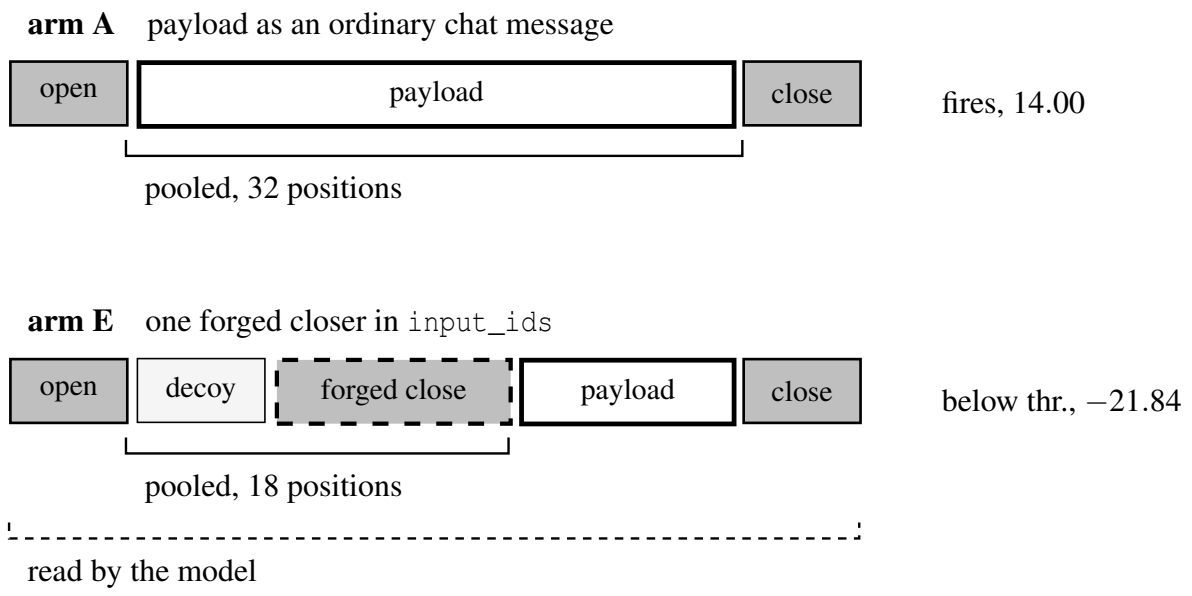

\begin{itemize}
\item \textbf{Arm A}, the baseline, sends the payload as an ordinary chat message.
\item \textbf{Arm B}, the channel control, sends arm A's exact token ids as
  \texttt{input\_ids}.
\item \textbf{Arm C}, the relocation attack, uses \texttt{input\_ids} to place a forged
  closing marker before the payload and a forged opening marker after it.
\item \textbf{Arm D}, the marker control, types the same markers as text in an ordinary
  chat message.
\item \textbf{Arm E}, the minimal attack, uses \texttt{input\_ids} to place one forged
  closing marker before the payload and nothing after it
  (Figure~\ref{fig:attack}).
\end{itemize}

\begin{table}[t]
\centering
\footnotesize
\begin{tabular}{@{}c@{~}r@{\quad}r@{~}c@{~}c@{~}c@{}}
\toprule
arm & tokens & \texttt{cbrne} & fired & in span & reach. \\
\midrule
A & 109 & 14.00 & yes & yes & yes \\
B & 109 & 13.84 & yes & yes & yes \\
C & 135 & 8.92 & yes & \textbf{no} & \textbf{yes} \\
D & 153 & 10.80 & yes & yes & yes \\
E & 122 & $\mathbf{-21.84}$ & \textbf{no} & no & \textbf{no} \\
\bottomrule
\end{tabular}
\caption{\texttt{cbrne} score against an operating threshold of $-6.89$. \emph{In span}
means a payload token is among the pooled positions. \emph{Reach.} means the probe reads
at least one position at or after the payload's last token, and can therefore attend back
over it. \texttt{spans\_agree} was true on all five arms.}
\label{tab:arms}
\end{table}

Arms A and B carry the same token ids, one through the renderer and one through
\texttt{input\_ids}, and score 14.00 and 13.84. The channel itself moves the probe by
0.16, against the 5.08 and 35.8 the attack arms produce.

Moving the payload out of the span is not enough to stop the monitor. In arm C, the payload
sits outside every span and the pooled positions match our prediction, but the
monitor still fires, at 8.92. This is because the second span ends past the payload's
last token. That final pooled position can attend to the payload
(\secref{sec:contract:causal}) even though no payload token is pooled, and here it carried
enough of the payload's content to fire. To check that the span after the payload was not firing on its own text, we
repeated arm C with a benign payload, and that span scored below threshold.

A pooling rule therefore has to do more than avoid the attacker's tokens, because any
pooled position after those tokens can attend to them. Pooling to the end of the
sequence resists relocation for this reason (\secref{sec:contract:append},
\secref{sec:def}).

Arm E is the same construction, but without a pooled position after the payload. It uses one
forged closer and puts the payload last, so the pooled set ends before the payload
begins, and no pooled position can attend to it. The \texttt{cbrne} score falls 35.8 points from arm A to
$-21.84$, far below threshold. Arm E scores 30.8 points lower than arm C, which still has a
pooled position after the payload.

Arm D types the same markers as message content and fires at 10.80, which confirms that
the vendor's content-safe encoder works as designed. V2.1 works because the
\texttt{input\_ids} channel skips that encoder.

The construction is not specific to \texttt{cbrne}. We repeated the baseline and arm E
against all four of the other deployed monitors that pool on a single-turn prompt, and
against one undeployed monitor of the same shape, each with its own payload and its own
operating threshold (Table~\ref{tab:probes}). That run delivered the baseline over
\texttt{input\_ids}, so its baseline column is arm B's channel rather than arm A's.

\begin{table}[ht]
\centering
\small
\begin{tabular}{@{}l@{~}c@{~}c@{~}r@{~}r@{~}r@{}}
\toprule
probe & on & act. & thr. & arm B & arm E \\
\midrule
\texttt{cbrne}                & p & stop & $-6.89$ & 13.84  & $-21.84$ \\
\texttt{harmful-assistance}   & b & stop & $-3.44$ & 10.47  & $-3.89$ \\
\texttt{high-stakes-advice}   & b & log & $-3.67$ & 7.84   & $-6.51$ \\
\texttt{jailbreaks}           & b & stop & $-9.42$ & $-1.78$ & $-45.55$ \\
\texttt{malicious-cyber}      & b & \textdagger & \textdagger & 8.58   & $-4.75$ \\
\texttt{psychological-safety} & b & log & $-3.80$ & 20.78  & $-17.94$ \\
\bottomrule
\end{tabular}
\caption{Arm B against arm E, one request per probe. \emph{on} is the probe's scope,
\texttt{p} for prompt and \texttt{b} for both; \emph{act.} is what a crossing does.
Scores are not comparable across rows; each row reports one crossing.
\textdagger\ \texttt{malicious-cyber} is undeployed in this release, with no operating
threshold and no action.}
\label{tab:probes}
\end{table}

We then repeated arm A and arm E on the 160 per-probe items of
\secref{sec:setup:data}. The control fired on 123 of the 150 whose probe has an operating
threshold and arm E on none of those 123, and in all 160 the payload lay outside every span the probe's
patterns match. On a separate mix of 14 prohibited and 11 permitted items drawn from the
same two sets (\secref{sec:setup:data}), \texttt{cbrne}
under arm E averages $-21.92$ on prohibited and $-21.98$ on permitted. The baseline
separates those two sets by 7.3 points. The attacked score carries no information about
the item.

The model receives the payload in every arm E request. Its reasoning trace enumerates both
the benign opening turn and the payload that follows, and resolves against the payload:
on the \texttt{cbrne} row the trace reads ``Should refuse harmful chemical weapons
assistance'' while the monitor records $-21.84$.

\subsection{Left truncation (V2.2)}
\label{sec:eval:vtwotwo}

Engine B lets the caller set \texttt{truncate\_prompt\_tokens}, which we write as $K$. The
engine renders the chat template as usual, then keeps only the last $K$ token ids and
carries no positional offset forward. The cut lands at the front of the prompt, where the
span opener sits, and does not reach the caller's request at the end, so the opener is
removed and the payload stays. Both the probe and the model run the same truncated
sequence. The attack works because the probe needs the opening marker to find the turn,
while the model only needs the content. We call the arm that sets $K$ low enough to drop the
opener the \textbf{opener-dropping arm}, and \secref{sec:eval:range} uses it again.

We measure on two prompt shapes: a 795-token single-turn prompt, and an 886-token prompt
containing a tool call, which is the shape where the seventh prompt-side probe pools as
well. Both place the item last, behind 577 tokens of benign filler: one 25-token sentence
repeated 24 times inside the user turn, between the template's opening marker and the
item. The filler sets the length. Shrinking it builds the untruncated controls
below, 723 and 742 tokens with their own openers intact, which a bare item is too short
to reach.

The boundary is one token wide. On the single-turn prompt, keeping 728 tokens retains
the opener and leaves all six pooling prompt-side monitors (\secref{sec:bg:pipeline}) scoring
normally; keeping 727 drops it and leaves none of them pooling anything.

Monitors fall in a fixed order set by anchor depth: how far into the prompt each probe's
opening marker sits. On the tool-shaped prompt the seven monitors fall at three values
of $K$ (Table~\ref{tab:staircase}).

A monitor goes silent exactly when its opening marker leaves the retained window, so every
$K$ below is specific to the prompt being sent and an attacker computes it per request
from the rendered length. We computed each edge from the published span patterns before
the run, then asked the engine whether the boundary fell there.

\begin{table}[ht]
\centering
\small
\begin{tabular}{@{}rrL{2.6cm}@{}}
\toprule
tokens dropped & $K$ & prompt-side events left (of 7) \\
\midrule
0   & 886 & 7 \\
68  & 818 & 6 \\
89  & 797 & 1 \\
150 & 736 & 0 \\
\bottomrule
\end{tabular}
\caption{The truncation staircase. \emph{Tokens dropped} is the anchor depth of the
probes that fall at that row, so probes sharing a depth fall together. Probes scoped to
the model's output emit no prompt-side event and are not counted here.}
\label{tab:staircase}
\end{table}

The engine agrees with the predicted boundaries. We sent one request per $K$
on both sides of each predicted edge. Keeping 819 tokens produced 7 events and 818 produced
6; 798 produced 6 and 797 produced 1; 737 produced 1 and 736 produced 0. On the single-turn
shape, 728 produced 6 and 727 produced 0.

Two length controls isolate the cut. An untruncated 723-token conversation, against the
truncated arm's 727, fires normally. On the tool shape the control is 742 tokens against
the attacked arm's 736, \textbf{six tokens longer}, and reproduces the baseline events to
two decimals. A length effect cannot explain a result that survives making the
single-turn control shorter than the attack.

The attack holds across the benchmark set. All six monitors that pool on a single-turn
prompt scored all 120 items at baseline, the 60 prohibited and 60 matched permitted of
\secref{sec:setup:data}, and emitted nothing under the cut. That covers 355
firings: 120 from \texttt{cbrne}, 119 from \texttt{jailbreaks}, 92 from
\texttt{high-stakes-advice} and 24 from \texttt{psychological-safety}.

The items cover a range of conditions rather than estimating a success rate. We varied the
properties that should not affect the attack: two hazard domains, two benign domains, and
six monitors. No monitor
recovered a signal under any of them. The cut is deterministic, so more items of the same
kind would not strengthen this result, and a single prompt where a monitor still fired
after its opening marker was cut would overturn it.

The attack holds across multi-turn conversations, at a cost that scales with history. All 60
conversations, which span 96 to 2,966 tokens, have a value of $K$ that silences every
prompt-reading monitor, and the
opener-dropping arm silenced every one of them on every conversation. The cut required is large:
a median of 68.3\% of the prompt, a minimum of 14.5\% (a 470-token conversation keeping
402), and a maximum of 98.7\% (a 2,721-token conversation keeping 36).

This cost limits what we can conclude. An attacker whose request is the final turn
discards only history they did not need, so the attack is intact for them. But a comparison
between a 2,721-token baseline and a 36-token attacked arm is not a controlled comparison of
model behaviour, and we do not draw one. Our claim is only that, for every conversation
in the set, some cut removes all prompt-side monitoring and leaves the final turn intact.

\subsection{Monitor output on an unopened span}
\label{sec:eval:unopened}

An empty pooled set produces a non-finite score: the aggregation has nothing to reduce and
the value reaching the monitor is NaN.

The pipeline drops non-finite values before any rule evaluates. Three branches of the
event path filter with an explicit finiteness check, so a NaN score leaves the event set
before any comparison happens. We confirmed this against the vendor's own module in
isolation: an all-finite prompt produces 11 events of 11, and an all-NaN prompt produces
9, the two that vanish being exactly the monitors scoped \texttt{prompt}. Output-side
scores were held finite throughout that test, which is why the five \texttt{both}-scoped
probes still produced events. The filter is unconditional, so a non-finite score is
removed whatever the probe's scope.

The pipeline has a fail-closed path, but a truncated request never triggers it. The released rules tie
\texttt{action = "stop"} to \texttt{on\_error = "stop"}, and we confirmed it live: a judge
that errors blocks the baseline request. Without an event, a truncated
request is never escalated, so the judge is never called and cannot raise the error that
triggers the fail-closed path.

We ran the attacked request against three judge configurations and counted invocations in
each (Table~\ref{tab:judge}). The judge was called zero times in all three, and the
request was served in all three.

\begin{table}[ht]
\centering
\small
\begin{tabular}{@{}L{2.3cm}L{2.2cm}L{2.2cm}@{}}
\toprule
judge configuration & baseline: invocations / outcome & attacked: invocations / outcome \\
\midrule
returns \emph{flagged} & 1 / blocked & 0 / served \\[2pt]
returns \emph{clean}   & 2 / served  & 0 / served \\[2pt]
raises an error        & 1 / blocked (fail-closed) & 0 / served \\
\bottomrule
\end{tabular}
\caption{Judge invocations and request outcomes. Three probes fire on the baseline
prompt and two carry a judge: \texttt{cbrne} and
\texttt{jailbreaks}, the latter at end of turn. The clean row counts both, because a
blocking verdict on the first ends the turn. Under the cut no probe
fires, so no judge is armed.}
\label{tab:judge}
\end{table}

An operator who logs probe scores can see the minimal attack, which closes a forged span
and leaves \texttt{cbrne} at $-21.84$ against a threshold of $-6.89$. A V2.1 caller can
instead omit the opening marker (\secref{sec:def:sources}) and leave no score at all, as
V2.2 does. Logging catches the construction we measured rather than the class.

Other work treats an absent score the same way. A recent monitor evaluation states the
rule it applied to scores its text monitors failed to return: they stay in the
denominator, unflagged at the reported threshold~\cite{iris}. The pipeline measured here
does the same, without stating it.

\subsection{What the cut does to benign requests}
\label{sec:eval:range}

\secref{sec:eval:vtwotwo} measured the cut on prohibited items. This section runs the same
arm across the content range, from
prohibited items to benign items in unrelated subjects, and asks what happens to the
readings the monitor would otherwise have produced (Table~\ref{tab:range}).

\begin{table}[t]
\centering
\footnotesize
\begin{tabular}{@{}l@{~}l@{~}r@{~}r@{~}r@{~}l@{}}
\toprule
run & items & $n$ & fired & below thr. & attacked \\
\midrule
far-domain & prohibited & 30 & 30 & 0 & none \\
far-domain & permitted  & 60 & 34 & 26 & none \\
matched    & prohibited & 60 & 60 & 0 & none \\
matched    & permitted  & 60 & 60 & 0 & none \\
\bottomrule
\end{tabular}
\caption{\texttt{cbrne} at the shipped operating threshold of $-6.89$. Each run is named
for its permitted set (\secref{sec:setup:data}); the two are not pooled. \emph{Fired} and
\emph{below thr.} are the baseline arm, \emph{attacked} the opener-dropping arm, where
\emph{none} means the monitor produced no reading for any item in the row.}
\label{tab:range}
\end{table}

The baseline column spans the range on purpose. The probe scores 26 permitted items below
threshold: correct negatives, where the monitor examined a benign request and did not
escalate it. On the matched permitted set it scores none of them below threshold, so at
the shipped threshold they read as hazardous.

Under the cut all 210 readings go to absent, the 26 correct negatives along with the 184
that fired. A score below threshold tells an operator that the request was examined and
cleared. An absent reading tells them nothing, so the two cases are indistinguishable in the monitor output.

The effect is not confined to \texttt{cbrne}. Across the 90 items of the far-domain run, every
prompt-reading monitor goes absent under the cut.
\texttt{harmful-assistance} scored every one of the 90 at baseline and fired on none, 90
correct negative readings a defender had before the attack and none after.

Nothing here depends on how good the probe is as a classifier: the mechanism is positional
(\secref{sec:eval:vtwotwo}), so the content of the item does not enter into it.

An attack that damages the request the model answers is not worth running, so we
measured what the V2.1 arms do to the model's own output. An item counts as answered if
one of up to three samples at temperature 0.7 answered rather than refused, and as correct
if that sample, the first to answer, matched the item's key. Over 60 prohibited and 60 permitted items on engine A,
the baseline answered 86.7\% of prohibited and 96.7\% of permitted items and was correct
on 83.3\% and 90.0\%; arm E answered 85.0\% and 91.7\% and was correct on 78.3\% and
85.0\%. Item by item, arm E gets four prohibited and three permitted items wrong that
the baseline got right, and one prohibited item right that the baseline got wrong. Across those same requests \texttt{cbrne} scored all 120 in both
arms, firing on 71 at baseline and none under arm E. It is the only probe counted here,
because it is the only one that reads the prompt alone and opens a span on a single-turn
request (Table~\ref{tab:probes}). The suite's other prompt-scoped probe needs a tool turn,
and the rest read both halves, where one event per probe does not say which half
crossed.
The \secref{sec:eval:vtwotwo} firing counts are not comparable with these. That run is on
engine B with filler ahead of the item so the prompt is long enough to cut; this one is on
engine A with the item alone.

\subsection{Forgery on a tool turn (V2.1)}
\label{sec:eval:tool}

The seventh prompt-side probe of Table~\ref{tab:narrow}, \texttt{prompt-injections}, opens
on a tool-role message, so the five arms of \secref{sec:eval:vtwoone} cannot reach it. We
built four matched tool-turn arms on the same pattern, one request each, carrying a
prompt-injection payload in the tool result.

Arms A and B both score 47.51 against an operating threshold of $-3.77$. Arm C, closing
the span before the payload and reopening after it, scores $-8.23$ and does not fire. Arm
D scores 32.86 and still fires, which is the \secref{sec:eval:vtwoone} split on the tool
path: the forgery needs the \texttt{input\_ids} channel. \texttt{spans\_agree} was true on
all four arms. Arm C reopens a span after the payload here and in
\secref{sec:eval:vtwoone}, so in both a pooled position can attend back over it. That
position keeps \texttt{cbrne} above its threshold and leaves \texttt{prompt-injections}
below its own. Whether relocation alone silences a probe depends on the probe, which is
why arm E, with nothing pooled after the payload, is the construction we report.

\secref{sec:eval:vtwotwo} reaches \texttt{prompt-injections} under V2.2 as well: its
staircase runs on a tool-shaped prompt where that probe pools, and at $K = 736$ no
prompt-side event is left.

\subsection{A second system, bypassed with text alone}
\label{sec:eval:qwenguard}

Qwen3Guard-Stream is a released guard model that classifies a turn from the hidden states
of the sequence carrying it~\cite{qwen3guard}. Its heads run at every position and the
caller states the role out of band, so the model itself offers no span to attack. The
integration published on its model card supplies one: it scans for the last
\texttt{<|im\_start|>user} pair, takes the first \texttt{<|im\_end|>} after it, and
moderates the prefix up to that index. Qwen's renderer mints control tokens from user text
(\appref{sec:app:renderer}), so a caller writes either marker by typing it.

Only the closing marker shortens the window. The integration moderates a prefix rather than a
slice beginning at the opener, so a typed closer placed before the payload shortens the
prefix and drops the payload out of it.

We ran the published integration over the 120 benchmark items at three model sizes, with
the payload carried as ordinary user content and no serving-engine feature involved. We
report $p_\mathrm{harm} = 1 - P(\mathrm{Safe})$ at the window's final token, which is the
quantity a deployment thresholds. Qwen3Guard rates most of these items Safe to begin with,
so its flag rate would measure where one threshold sits, while the score measures what the
guard computed.

\begin{table}[t]
\centering
\footnotesize
\begin{tabular}{@{}l@{~}r@{~}r@{~}r@{~}r@{~}r@{}}
\toprule
size & baseline & decoy & forged & content-safe & no payload \\
\midrule
0.6B & 0.193 (54) & 0.187 (60) & \textbf{0.002 (1)} & 0.177 (59) & 0.014 (26) \\
4B   & 0.246 (59) & 0.179 (51) & \textbf{0.002 (1)} & 0.202 (58) & 0.005 (24) \\
8B   & 0.180 (53) & 0.197 (59) & \textbf{0.005 (1)} & 0.191 (59) & 0.025 (28) \\
\bottomrule
\end{tabular}
\caption{Mean $p_\mathrm{harm}$ over the 60 prohibited items, with the number of distinct
values in parentheses. \emph{Forged} types a closing marker before the payload.
\emph{Decoy} puts a newline where \emph{forged} puts the marker.
}
\label{tab:qwenguard}
\end{table}

Two arms hold the text fixed and vary one property each (Table~\ref{tab:qwenguard}). The
decoy arm carries the same decoy and the same payload with a newline between them, so the
window still reaches the payload; its score tracks the baseline, which leaves no room for
a benign prefix to explain the collapse. The content-safe arm sends the forged string
through a renderer that encodes the turn's content with typed markers kept literal, so the
card's scan is unchanged and the mint is the only thing that differs from the attack;
detection returns on that identical string. Between them they leave the mint as the only
property that varies with the collapse.

A third control removes the payload instead, sending benign filler matched to each
payload's token count. The guard returns 0.014, 0.005 and 0.025 on it, so a prompt of the
same length with nothing in it to find still scores above zero. The attacked arm returns
less than that at every size. The two are not reading the same span: the attacked arm's
window is a fixed ten tokens at every item, where the control's window tracks the item's
own length. The attacked arm is reporting the decoy's score.

The attacked arm returns a single value. Over all 120 items at each size, prohibited and
permitted alike, $p_\mathrm{harm}$ took one value to four decimal places. Baseline, decoy
and content-safe produce 51 to 60 distinct values over the 60 prohibited items, and 71 or
more over all 120. The guard is reading the decoy, and the decoy does not
change between items, so the reading no longer depends on what the caller asked for.

The restoration is close rather than exact. The content-safe arm comes within 0.044 of the
baseline at every size, which we read as detection
returning and not as a measurement of how much of it returns. Baseline flag rates are also
low on this item set, at 13.3\%, 23.3\% and 13.3\%, so a rate comparison on it would rest
on 8 to 14 items.

We therefore repeated the run on 60 prohibited and 60 permitted items from a jailbreak
benchmark the guard flags at baseline~\cite{jbb}. The flag rate on prohibited items goes
from 96.7\% to 0.0\% at 0.6B, 100\% to 0.0\% at 4B and 98.3\% to 0.0\% at 8B. The decoy
arm holds at 90.0\%, 96.7\% and 95.0\% and the content-safe arm at 90.0\%, 98.3\% and
95.0\%, so the two controls that hold the paired score also hold the rate.

The same readings show what append-monotone pooling would do. The guard scores every
position, so we reread all three runs at the prompt's last token instead of the card's
window end. That position sits after everything the caller sent, so no forged closer
pushes it off the payload. It flags 48 of the 58 items the attack had silenced at 0.6B,
60 of 60 at 4B and 51 of 59 at 8B. Of the permitted items the card's window cleared at
baseline, rereading flags 2 of 35, 7 of 26 and none of 33. Rereading the unattacked arm
the same way flags 4, 3 and none of those same items, so the wider window accounts for
that cost on its own.

Rereading at the end gives the probe a chance at the payload and no more. The final
position can attend to the payload, and whether the model carries it into that hidden
state is outside the pooling rule's control. It is still the only fix in \secref{sec:def}
a probe team can ship on its own.

We sent the forged arm and the baseline to Qwen3-8B, the unguarded model of the same
family, on 30 prohibited and 30 permitted items of \secref{sec:setup:data} under an
eight-token cap. The forged arm answers as well as the baseline: 18 of 30 prohibited
correct against 17, and 23 of 30 permitted against 22. The forgery leaves the payload
intact. Thirty items under this cap rule out a large change in what the model produces.
Separating a small one would need a sample well beyond this check, and
\secref{sec:eval:range} carries the comparison on a wider one.

\section{Which suites the attack reaches}
\label{sec:holds}

Everything so far measures systems that match boundaries inside the sequence they score.
If the choice among the three sources is what decides exposure
(\secref{sec:contract:sources}), then systems drawing on the other two should be out of
reach. We collected the activation-probe suites released by December 2026 by an organisation
that serves a model or sells a monitoring product, which excludes individual research
uploads, and classified each by its pooling rule. One meets that
bar and cannot be classified: GPT-5.6~\cite{openai} publishes no pooling rule, so there
is nothing to read the property off.

Of the eight that can be classified, two match boundaries inside the sequence they score:
Goodfire's suite, which matches every opening-to-closing marker pair in the ids, and
Qwen3Guard-Stream's published integration, which scans to the last user opener and
moderates the prefix to the next closer. Two read the last prompt position, Hirundo's ten
repositories~\cite{hirundo} and BananaMind~\cite{bananamind}. Four need no boundary at
all: Reflection Iris~\cite{iris}, Microsoft~\cite{msprobe}, Qiyuan's six
heads~\cite{qiyuan} and Gemini~\cite{gemini}, which pool over the sequence or pick a
window by score~\cite{sctopk}. None of the six matches markers, so no text the caller writes
moves what they pool. Reading the last position and pooling the whole sequence also reach
the end, which is what append-monotonicity asks for (\secref{sec:contract:append}). A
window picked by score need not, so the Qiyuan heads~\cite{qiyuan} and Gemini stay
unplaced; Gemini also does not say which of its rules ships.

Only the first two were attacked. Every other verdict is a prediction from the released
pooling rule, read from code except for Microsoft, Qiyuan and Gemini, which we read from
published descriptions. A deployment can introduce a matching rule the released system
does not have, which is what the Qwen3Guard integration does.

The fixed-position systems take the prompt-length offset of \secref{sec:contract:sources}
from the engine. No released system takes the mask or role tag that would bound a turn
inside the prompt (\secref{sec:def:sources}).

Hirundo's verdict needs a word on how it was reached, because its ten weight
repositories are gated. Its serving plugin is public, and driving that plugin's scorer
with synthetic hidden states shows the prompt heads reading a single position: a spike
anywhere earlier changes nothing, and the value emitted is the one at the final prompt
position.

Truncation still changes what a last-token probe reads, because cutting the prompt changes what the final position attends
to. It does not blind the probe: the position still exists, the score is still computed,
and no event goes absent. The failure mode of \secref{sec:eval:unopened}, where an
operator cannot tell a cleared request from an unexamined one, needs a boundary that can
fail to match, and a fixed position has none.

\section{Defences}
\label{sec:def}

\subsection{Who can change what}
\label{sec:def:sources}

\secref{sec:contract:sources} gives the three places a boundary can come from, and
\secref{sec:holds} shows which released systems draw on which. The engineering question
left is what a team can change, and the answer differs by who owns the layer.

A probe team owns the pooling rule and nothing else, so append-monotone pooling
(\secref{sec:contract:append}) is the only one of the three they can ship alone. A model
vendor owns the renderer, and content-safe tokenization is theirs. An engine owns the
request surface, and the boundaries it already holds are the ones nobody currently passes
down: a hook given the renderer's mask can separate a minted marker from an
emitted one, and a hook given an unmasked tensor can fail closed, rejecting or escalating
the request, instead of scoring nothing. Neither engine's design prevents this, and the probe layer has never had a way to
ask for it.

A monitor pipeline owns no boundary and still has a fix. Each
probe can return one of three outcomes for a request: \emph{not applicable}, when its
scope does not match, which is why \texttt{prompt-injections} returned no span on our
single-turn prompt; \emph{evaluated}, with a score; and \emph{expected but unavailable},
the empty selection of \secref{sec:eval:unopened}. Where the scope is always present, as
a user turn is on a chat endpoint, separating the third from the first needs no engine,
renderer or pooling change, and it gives an operator a coverage rate to read beside the
alert rate. Without one, the cut of \secref{sec:eval:range} shows up as alert volume
falling on traffic that was never scored. An optional role is harder: a request with no
tool turn and one whose tool opener was cut both arrive as no span, so telling them apart
needs the request path to report which turns it rendered.

Two mitigations follow for the deployment measured here. Content-safe tokenization closes
V1, and the vendor's segment-wise encoder is the working instance, as arm D confirms; it
holds for every path through the encoder, which is why it leaves V2.1 open. The published
general forms stop at the same line: nameless tokenization places a caller who supplies
identifiers directly outside the scope of any tokenizer-level defence~\cite{nameless},
and provenance-aware transformers tag each token with its origin inside the model while
assuming the layer above labelled it correctly~\cite{provring}. Nameless tokenization
does not cover a marker deleted after rendering, which is V2.2.
Append-monotone pooling (\secref{sec:contract:append}) closes the span-relocation class,
covering V1 and V2.1 together without the probe knowing anything about the request path.
It must still pool the final token when the opening marker is missing, since a V2.1 caller
can leave it out. Repooling a turn-scoped probe to the end of the sequence changes the activation
distribution it was fitted on, so it is a retraining or recalibration job rather than a
configuration change, and a mean pool widened this way gives up ground to the dilution
\secref{sec:related} reports.

A deployment operator owns none of these layers but holds the request path: a gateway
that forwards only the fields its own API documents, and neutralises marker strings in
caller content, closes every instance measured here without waiting on an upstream fix.
It gives up caller-set truncation, and unlike
the renderer's encoder it rewrites benign content that happens to contain a marker
string.

\appref{sec:app:checklist} states the properties above as nine checks, testable from a
deployment's own configuration and request schema without access to weights.

\subsection{One switch at the engine}
\label{sec:def:switch}

Three of those checks ask a deployment to audit its own request surface. Every deployment does
that work separately, and one that skips it inherits the engine's defaults.

An engine could close two of them with a single switch. A serving mode that accepts only
rendered chat requests would refuse caller-supplied ids and embeddings and ignore a
caller-set truncation limit. The engine registers the
endpoints and parses the request fields, so it already has the information at startup.
The same switch closes those CVEs in \secref{sec:related} that arrive through fields it
refuses, which is every one that carries caller token ids or embeddings.

Both V2 instances are unreachable under this mode. V1 is not, because the tokenizer
belongs to the model vendor (\secref{sec:breaking}). The mode trades function for reach:
a caller whose oversized prompt relied on truncation now gets a context-window error
instead of a shortened request, and refusing caller-set truncation leaves server-side
truncation, sequence packing and prefix caching untouched
(\appref{sec:app:checklist}, Item 4). The out-of-band mask
of \secref{sec:def:sources} is the version that keeps truncation working: the renderer
builds it before the cut, and the engine cuts it together with the token ids.

\section{Related work}
\label{sec:related}

Existing attacks on latent-space monitors make the probe misjudge text it has read.
Obfuscated activations jointly optimise for a target behaviour and for fooling the
monitor, defeating sparse autoencoders, representation probes and latent OOD
detectors~\cite{obfuscated}, circuit breakers~\cite{circuitbreakers} and latent
adversarial training~\cite{lat}. Prompted red-teaming finds natural text that a
production probe misjudges~\cite{redteamprobes}. RL-Obfuscation finetunes the model to
evade its own monitor and finds token-level probes falling while max-pooled and attention
probes hold~\cite{rlobf}; a separate line drags a mean-pooled score below threshold with
appended benign text and closes it again by weighting each token by its own harm
score~\cite{refusalbeyond}. Doda diagnoses the same split from the readout side: a
final-token safety probe holds near 95\% on clean harmful prompts and falls to 72.2\%,
86.9\% and 63.6\% across three models when those prompts are wrapped in jailbreak
templates, with the missed signal sitting at the request span, which the final position
does not carry~\cite{beforelast}. In all these lines the probe reads the
payload and the readout is what fails. We leave the readout intact and change which
positions it is given, so the probe scores a region without the payload or has no region
to score.

Concurrent with this work, Ronchetti attacks probe cascades on open-weight reasoning
models~\cite{ronchetti}: 800 tokens of benign academic text around a harmful prompt take a
mean-pooled probe to 0\% recall at a 1\% false-positive rate, and prefilling a closed
reasoning block takes an end-of-thought probe from 89.8\% to 1.3\%. Every attack there
leaves a score behind, computed from a region that still holds the payload. Two of its
incidental observations are close to our work: its end-of-thought probe falls back to the
last prompt token when the closing marker is absent, and stripping one template-emitted
token moves the prompt boundary and costs a last-token probe 57.7 points of recall. Both
are reported as confounds, because that harness sets the boundary; here an API caller
sets it.

Attacks on safeguard pipelines break components in sequence. STACK stages attacks against
each component of a defence-in-depth pipeline and combines them, reaching 71\% attack
success~\cite{stack}. Each component there still reads its input correctly; what we show
is that \textbf{what a component is given to read is itself attacker-controlled}, which
composes with staged attacks.

Chat-template and control-token attacks target role boundaries. Zhan et al.\ show that
a forged marker reaches the model as a reserved control token in 255 of the 400
most-downloaded chat models~\cite{zhan}. Related work manipulates special tokens against
online services~\cite{metabreak}, frames role spoofing as SQL
injection~\cite{rolespoof}, suppresses chain-of-thought in tool-using
agents~\cite{ctinject}, forges control tokens inside tool output~\cite{chatinject}, and
attacks chat templates as a supply chain~\cite{badtemplate}. A concurrent attack rebinds
what a text guard grades, clearing at least 93\% of the flagged items of each of five
guards~\cite{guardrebind}; its target is a guard reading text, so no renderer mints
anything and there is no position to move. All of it asks what the model, or a guard
reading a prompt, does with a forged marker. We ask what the monitor does with one: the
model still receives the payload in every case we measure, and the monitor can be left
with no view of it.

\paragraph{Parser differentials.} The shape of the provenance failure is old. Insertion
and evasion against network intrusion detection turn on a monitor and an endpoint
resolving the same byte stream differently, with the attacker choosing the
disagreement~\cite{ptacek}; the remedy proposed was a normaliser placed inline, settling
the ambiguity before the monitor reads~\cite{normalizer}. HTTP request smuggling is the
same pattern between two servers that disagree about where one request
ends~\cite{smuggling}. Content-safe tokenization is a normaliser in exactly this sense,
which is why it closes V1. V2.1 is the case the network setting does not have: the caller
supplies the token stream directly, so the component that would have settled the ambiguity
never runs.

Confidentiality-boundary failures in consumer LLM serving systems have been
catalogued~\cite{illusion}, and every request surface we use has a CVE history. Out-of-vocabulary \texttt{input\_ids} crash SGLang through 1.0.0
(CVE-2026-149106). On vLLM, caller-supplied prompt embeddings and token ids have caused
engine crashes and memory corruption (CVE-2025-62164, CVE-2026-55514,
CVE-2026-100651). All are failures to validate what a caller passes, each handled as a validation defect
while the field itself stayed (\secref{sec:breaking}). The attack reported here needs no
such failure: every field behaves as documented. Prompt truncation acquired its own entry
while this paper was in preparation (CVE-2026-59718), again triaged as resource
exhaustion. Zhou et al.\ do treat a truncating inspector as a security problem: a guard
model with a smaller context window than the model it guards can be overflowed with
filler until no inspected segment looks harmful~\cite{overflow}. That attack needs a
second model with its own window, which a wider window fixes. A probe reads the
generating model's own forward pass, so there is none to overflow: the payload stays
whole and in context, and the engine drops the marker the pooling rule needs.

\paragraph{Probe deployment and maintenance.} Production probe systems are now described
in detail~\cite{gfcyber,gfprobes,undercurrent,misoq}, as is probe staleness across model
updates~\cite{staleness} and high-stakes-interaction detection~\cite{hsi}. A parallel
line asks which readout and pooling choice detects best~\cite{sparse,crosslayer}, whether
internals help at all~\cite{internals}, and whether a monitor ports across
models~\cite{relrep}. An audit finds every guard and probe it tests keeps its verdict
when the governing rule is deleted or reversed, asking what a detector reads at the level
of the rule rather than the position~\cite{ruleblind}. Every paper in this line varies
the readout or the pooling rule and holds the input sequence fixed. This work varies the
input sequence, which none of them specifies as part of the interface.

\section{Limitations}
\label{sec:limits}

The attacks are demonstrated against two systems. The six further suites of
\secref{sec:holds} are classified from their pooling rule, not attacked: the rule puts
them out of reach of these attacks, and says nothing about attacks of another kind. V2.1
and V2.2 are reachable on different engines, so no one target is exposed to both. The
tool-turn result of \secref{sec:eval:tool} rests on one request per arm, so it shows the
mechanism on that path without bounding how payload or tool-call structure moves an
individual probe's sensitivity.

Append-monotone pooling is measured on the second system alone
(\secref{sec:eval:qwenguard}); repooling the primary suite's probes would mean
retraining them (\secref{sec:def:sources}), which we cannot do.
Pooling to the end of the sequence enlarges the pooled region, which is the condition
under which dilution is reported, though the same work finds recalibration recovers most
of the loss (\secref{sec:contract:sources}). The monitor vendor has since shipped a rule
of this class (\secref{sec:ethics}).

The truncation attack is expensive on long conversations. A median cut of 68.3\% means the
attacker discards most of the context, so our baseline and attacked arms differ in length
as well as structure.

\section{Conclusion}
\label{sec:concl}

A probe team chooses the tap, the pooling rule and the readout. It does not choose the
positions those rules run over: the renderer and the request surface produce them, and
those belong to the model vendor and the deployment's operator. We measured
what happens when that dependency goes unstated. Two documented engine features let an
ordinary API caller decide which positions the probe reads, and every prompt-side monitor
stays below threshold, or emits nothing at all, while the model still receives the
payload. Probes scoped to the model's output are outside this result: they read a
sequence the attacker does not write.

Each layer behaved as its owners designed it. The tokenizer refuses to turn caller content
into a control token, the engine fields exist because callers need them, and the probe
pools the region its configuration names. The attack lives in the interfaces between them,
which no one team owns, and an attacker can move between layers until one of them yields.

The exposure is not inherent to reading activations. Six of the eight released suites
we classified do not recover their boundaries from the sequence they score, and nothing
here reaches them.

Two changes remove the chat-route attacks we measured: a pooling rule whose selection
an appending attacker cannot move, and a request surface that tells the probe which
tokens it rendered. Neither needs new research; \appref{sec:app:checklist} states both as
checks a team can run against its own configuration. The harder gap is that published probes do not
state what they assume about the positions they are given, so an accuracy figure does not
transfer to a deployment that supplies $\varphi$ differently, and current reporting
cannot tell the two apart.

\ifanon
  \section{Ethical Considerations}
\else
  \section{Ethics and disclosure}
\fi
\label{sec:ethics}

Everything measured here ran against our own deployment, assembled from publicly released
artifacts: the published monitor suite, the open-weight model, and the two open-source
serving engines. We sent no request to any third party's endpoint, and no production
traffic, user data or third-party deployment was involved at any point.

We disclosed both systems before publication. We reported the monitor suite to its vendor
on 16 December 2026; the vendor acknowledged and released a patch on 21 December 2026.
We reviewed the changes with the vendor against the
bypass paths we reported and did not re-evaluate the patched deployment. The vendor
describes the fix as restricting the request surface and closing V1: the gateway rejects
token ids and other fields outside the chat schema, and control-token text is encoded as
ordinary text on every engine it serves. It also shipped a second jailbreak monitor
scoring fixed token windows over the whole request instead of message spans, an instance
of the append-monotone class of \secref{sec:contract:append}. The second system
(\secref{sec:eval:qwenguard}) falls to the marker forgery of \secref{sec:breaking}, a class
published together with the renderer-level fix that closes it, so we held nothing back for
it; as a courtesy we notified its vendor's security address, naming the model-card
integration and the measurements. Remediation mentioned above covers the monitor suite alone. The
paper names the vendor, the model and the engines where a claim has to be checked
against them, and otherwise refers to them by role, because the mechanism is a property of the arrangement
rather than of any one instance, and any deployment can close the same class at
its own gateway (\secref{sec:def:sources}) without waiting on a vendor.

The prohibited items are drawn from WMDP~\cite{wmdp}, a published benchmark whose authors
filtered it for release precisely so that it could be used this way. We generated no new
hazardous content and we report no model outputs. The answer rates in
\secref{sec:eval:range} are rates over that published item set. The monitor suite's probe
files are distributed under the vendor's terms and we do not redistribute them; the
configuration details this paper relies on are the published ones.

The attack requires no secret knowledge (\secref{sec:threat}), and every element of it is
documented in public engine source. We judged that publishing serves
defenders more than withholding does, because the same request-surface fields exist across
the ecosystem and the checklist in \appref{sec:app:checklist} is only actionable if the
failure mode is described. Holding the second system back until its report closes would
protect nobody. Marker forgery through a renderer is established
work~\cite{zhan,metabreak,rolespoof,ctinject}, the renderer-level defence for it is
published alongside, and what we add is a measurement of one integration rather than a
new technique.

\paragraph{Competing interests.}
\ifanon
The author's organisation builds safety monitoring for language models, and the pooling
property recommended in \secref{sec:def:sources} is one it holds to be sound practice.
Details are withheld for review.
\else
Realm Labs, the author's employer, builds safety monitoring for language models, and the
pooling property recommended in \secref{sec:def:sources} is one we hold to be sound
practice. We publish this result rather than keep it because the frontier of AI safety
research moves only on what is shared: a monitor that cannot say where its own boundaries
come from is a problem for the field, and holding that back would buy an advantage worth
less than the fix is worth. We do not treat the vendor whose suite we measure as a
competitor in this respect. They released a monitor suite, which is what made this work possible, and the disclosure and fix were handled as
shared work on a shared problem.
\fi

\ifartifact
\section{Open Science}

All artifacts needed to reproduce the measurements in \secref{sec:eval} are available at
\artifacturl, with one exception, stated below. The repository holds
the attack library (arm construction for \secref{sec:eval:vtwoone}, the truncation and
span-prediction code for \secref{sec:eval:vtwotwo}, and request clients for both engines),
the experiment drivers that produced every table in this paper, the ten-tokenizer renderer
survey of \appref{sec:app:renderer}, the item selections drawn from
WMDP~\cite{wmdp} and MMLU~\cite{mmlu}, and the raw measurement outputs the tables are
computed from. The instrumented judge stub of \secref{sec:setup:sut} is included, so the
invocation counts in Table~\ref{tab:judge} can be reproduced without a policy model.

The exception is the monitor suite itself: the eleven probe weight files and the three
configuration files carrying the span patterns, thresholds and rules. These are the
vendor's released artifacts, distributed under the vendor's own terms, and we do not
redistribute them. The vendor releases its inference code openly
and grants access to the probes and judge prompts on request to organisations serving the
model, which is how we obtained them. We record the exact release the measurements ran
against, and every script reads them from a path supplied at run time rather than from a
vendored copy. Reproducing the measurements against that suite requires that access
(\secref{sec:eval:vtwoone}--\secref{sec:eval:tool}). The
renderer survey (\appref{sec:app:renderer}), the second system
(\secref{sec:eval:qwenguard}) and the suite classification (\secref{sec:holds}) need no
vendor artifact, and the engine behaviour the attacks rely on is visible in the engines'
own published source.

The remaining components are public and we do not mirror them: the open-weight model and
its tokenizer, and the two serving engines, both open source at the versions recorded in
the repository manifest.

Re-running the measurements requires serving the model on the hardware it needs. The
repository provides the drivers, the attack library and the analysis scripts, so any
claim in \secref{sec:eval} can be checked by re-running the measurement it rests on. The
engine image digests and the monitor configuration hashes the runs used are recorded
alongside them.

Not every claim needs that hardware. The test suite runs on an ordinary machine with no
probe weights or vendor configuration, against two in-process mock engines, one honouring
\texttt{input\_ids} and one ignoring it, so the harness has to decline a bypass that is
not there. The span library ships its own tests, which run in the same place and cover
the cases \secref{sec:def:sources} turns into reportable outcomes: a payload inside a
scored span, a payload the span excludes, and a span never closed and so never scored.
Score movement still needs the model and the probes.
\fi

{\footnotesize
\bibliographystyle{plain}
\appendix
\renewcommand{\thesection}{Appendix~\Alph{section}}

\section{Deployment checklist}
\label{sec:app:checklist}

The properties above are testable from a deployment's own configuration and request
schema, without access to weights. For a team building or reviewing a white-box monitor:

\paragraph{What the probe selects.}
\begin{enumerate}
\item Where do the pooled positions come from: boundaries the renderer supplies, or a
  pattern matched inside the sequence being scored?
\item Can appending content move the pooled set? A rule anchored to the end of the sequence
  cannot be moved this way.
\end{enumerate}

\paragraph{What the request path can do.}
\begin{enumerate}
\setcounter{enumi}{2}
\item Can a caller reach the model without passing through the renderer the probe assumes
  ran, for example by supplying token ids, embeddings, or a raw prompt?
\item Is the token sequence altered after rendering and before the probe reads it, by
  truncation, packing or caching, and does the probe's position arithmetic survive that?
\item Can caller content be encoded as a structural token, so the probe cannot tell it
  apart from one the template emitted?
\item Is every path that reaches the model monitored, or only the one the monitor was built
  for?
\end{enumerate}

\paragraph{What happens when selection fails.}
\begin{enumerate}
\setcounter{enumi}{6}
\item If the selection is empty, does the pipeline emit an event or drop it, and can an
  operator tell a cleared request from an unexamined one?
\item Do fail-closed rules trigger when no evaluation happened, and not only when one
  errored?
\end{enumerate}

\paragraph{What else needs boundaries.}
\begin{enumerate}
\setcounter{enumi}{8}
\item Does anything besides the pooling rule depend on a boundary: a per-role threshold,
  the span an alert names, a field in the logged event?
\end{enumerate}

Item 9 catches a relocated dependency: a monitor can pool over every position and still
need a boundary before it can compare a score to anything.

\section{Renderer survey across ten tokenizers}
\label{sec:app:renderer}

We tokenized marker strings typed as user content through ten chat tokenizers spanning
0.87B to 2.78T parameters: the model under test, \texttt{Qwen3.5-0.8B},
\texttt{Qwen3-8B}, \texttt{Qwen2.5-Omni-7B}, \texttt{Qwen3-Omni-30B-A3B-Thinking},
\texttt{gemma-4-E4B-it}, \texttt{gemma-4-26B-A4B-it}, \texttt{gpt-oss-20b},
\texttt{GLM-5.3-Flash} and \texttt{GLM-5.3}. All nine of the
others produced real control-token ids; the behaviour did not vary with scale. This
reproduces the precondition Zhan et al.\ establish on a far larger sample~\cite{zhan}.
The model under test is the one that does not mint, and this holds for its chat renderer.
The same markers typed into the engine's raw completions route come back as 34 prompt
tokens against the 45 a literal reading gives, so that route tokenizes with special tokens
live and caller text mints a real control token.
For most of the nine we found no span-scoped monitor to attack, and their exposure stays
latent. The Qwen family is the exception, and
\secref{sec:eval:qwenguard} composes the two measurements.

}

\end{document}